\documentclass[
reprint,
amsmath,
amssymb,
aps,
prl,
10pt,
tightenlines,
superscriptaddress,
nofootinbib,
preprintnumbers,
notitlepage]{revtex4-2}

\input{preamble}

\newcommand{\SMfirst}{}
\newcommand{\SM}{}
\newcommand{\MainFigDP}{\cref{fig:darkphoton_final}}

\begin{document}

\preprint{CERN-EP-2026-033}

\title{\vspace*{-0.2in}
{\Large An Expanded Search for Dark Photons with FASER at the LHC} 
\bigskip \\  
FASER Collaboration
\vspace*{-0.1in}
}

\begin{figure}[h!]
\vspace*{-0.8in}
\begin{flushleft}
\includegraphics[width=0.13\textwidth]{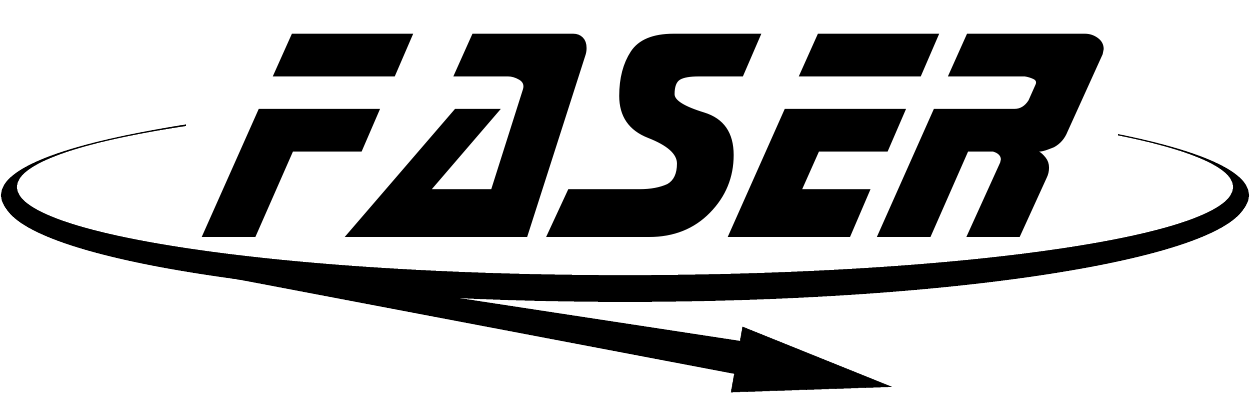}
\end{flushleft}
\end{figure}

\author{Xiaocong Ai\,\orcidlink{0000-0003-3856-2415}}
\affiliation{School of Physics, Zhengzhou University, Zhengzhou 450001, China}
  
\author{Saul Alonso Monsalve\,\orcidlink{0000-0002-9678-7121}}
\affiliation{Institute for Particle Physics, ETH Z\"urich, Z\"urich 8093, Switzerland}

\author{John Anders\,\orcidlink{0000-0002-1846-0262}}
\affiliation{University of Liverpool, Liverpool L69 3BX, United Kingdom}

\author{Emma Kate Anderson\,\orcidlink{0000-0002-0161-4560}}
\affiliation{CERN, CH-1211 Geneva 23, Switzerland}

\author{Akitaka Ariga\,\orcidlink{0000-0002-6832-2466}}
\affiliation{Albert Einstein Center for Fundamental Physics, Laboratory for High Energy Physics, University of Bern, Sidlerstrasse 5, CH-3012 Bern, Switzerland}
\affiliation{Department of Physics, Chiba University, 1-33 Yayoi-cho Inage-ku, 263-8522 Chiba, Japan}

\author{Tomoko Ariga\,\orcidlink{0000-0001-9880-3562}}
\affiliation{Kyushu University, 744 Motooka, Nishi-ku, 819-0395 Fukuoka, Japan}

\author{Jeremy Atkinson\,\orcidlink{0009-0003-3287-2196}}
\affiliation{Albert Einstein Center for Fundamental Physics, Laboratory for High Energy Physics, University of Bern, Sidlerstrasse 5, CH-3012 Bern, Switzerland}

\author{Florian~U.~Bernlochner\,\orcidlink{0000-0001-8153-2719}}
\affiliation{Max-Planck-Institut f\"ur Physik (Werner-Heisenberg-Institut), Boltzmannstr.~8, D-85748 Garching, Germany}

\author{Jianming Bian\,\orcidlink{0000-0003-3739-5424}}
\affiliation{Department of Physics and Astronomy, University of California, Irvine, CA 92697-4575, USA}

\author{Tobias Boeckh\,\orcidlink{0009-0000-7721-2114}}
\affiliation{CERN, CH-1211 Geneva 23, Switzerland}

% ...

\begin{abstract}
\bigskip
We present an expanded search for dark photons and other dark sector particles decaying to charged-particle final states using \invfb{177} of $\sqrt{s} = 13.6$~TeV proton-proton collision data collected in 2022–2024 by FASER. New signal regions significantly improve the efficiency for dark photons decaying to $e^+e^-$ pairs, and for the first time, provide sensitivity to $\pi^+\pi^-$ and $\mu^+\mu^-$ final states. No events are observed, yielding world-leading constraints on dark photons with masses of 15–155 MeV and new constraints on several other dark-sector models.
\medskip

\begin{center}
    \parbox{0.8\textwidth}{%
      \centering
      Dedicated to the memory of Dave Casper
    }%
  
\end{center}
\end{abstract}

\maketitle

\section{Introduction \label{sec:introduction}}

Understanding\blankfootnote{
\begin{center}
\copyright~2026 CERN for the benefit of the FASER Collaboration. Reproduction of this article or parts of it is allowed as specified in the CC-BY-4.0 license.  
\end{center}
} the particle nature of dark matter (DM) is one of the most important open questions in physics. A compelling class of solutions posits a ``dark sector'' of particles and forces that interact with the Standard Model (SM) through renormalizable couplings, allowing dark sector particles to be produced in high-energy collisions. The canonical benchmark is the dark photon, the gauge boson of a dark $U(1)$ symmetry that couples to SM fermions through kinetic mixing with strength $\varepsilon$~\cite{Holdom:1985ag}. Dark photons can be produced in large numbers in proton-proton ($pp$) collisions at the Large Hadron Collider (LHC) and travel hundreds of meters before decaying into charged particles~\cite{Feng:2017uoz}.

FASER is designed to search for dark photons and other light, long-lived particles (LLPs) produced in collisions at the ATLAS interaction point (IP1)~\cite{Feng:2017uoz,FASER:2018eoc,FASER:2022hcn}. In this letter we present a significantly expanded search for dark photons using a combined 2022–2024 dataset of $\sqrt{s} = 13.6$~TeV $pp$ collisions, corresponding to an integrated luminosity of \invfb{177}. Relative to the  previous analysis, which was based on \invfb{27} of data~\cite{FASER:2023tle}, the signal efficiency is improved with two new analysis strategies. The first targets dark photons decaying downstream of the decay volume, in the tracking spectrometer, and the second extends FASER's sensitivity to non-electron charged particle final states. 

\section{The FASER Detector} \label{sec:faser_detector}
The FASER detector, described in detail in Ref.~\cite{FASER:2022hcn}, is located in the TI12 tunnel $\sim480~$m away from IP1. It is aligned with the collision axis line-of-sight (LOS); however, due to the crossing angle at IP1, the LOS is offset vertically with respect to the center of the detector. The shift in the LOS differed between the \invfb{57} of data collected in 2022/2023 ($\sim 6.5$~cm below the center of the detector) and the \invfb{120} of data collected in  2024 ($\sim 8.9$~cm above), and was accounted for in our simulations. Most background particles are absorbed by the $\sim100$~m of rock between IP1 and FASER or deflected by the LHC magnets. The detector, sketched in \cref{fig:dark_photon_sketch}, consists of a front scintillator veto system, the passive FASER$\nu$ emulsion detector (not used in this analysis), the interface tracker, a scintillator veto station, a decay volume 1.5~m in length, the timing scintillator station, a tracking spectrometer~\cite{FASER:2021ljd} 2.5~m in length, the preshower (PS) scintillator system, and the electromagnetic (EM) calorimeter. The tracking spectrometer comprises three stations, numbered 1--3 from upstream, each consisting of three planes of eight double-sided ATLAS semiconductor tracker barrel modules~\cite{Abdesselam:2006wt}, which have a hit position resolution of $\sim20$~$\mu$m in the precision coordinate (y) and 0.6~mm in the other coordinate (x), using the coordinate system shown in \cref{fig:dark_photon_sketch}. To separate the highly-collimated oppositely-charged particles in the decay volume and to measure the momentum in the tracking spectrometer the system includes three 0.57~T dipole magnets. The active area of the detector is a 10~cm radius circle defined by the aperture of the magnets.

Prior to 2024 data taking, a dual readout system for the calorimeter, enabling simultaneous high- and low-gain readout, was installed, allowing signals from both muons and multi-TeV EM showers to be measured~\cite{Jakobsen:2025fpf}, and a sixth veto scintillator layer was added to the readout. The offline reconstruction software  used in FASER is based on Athena~\cite{2021zndo...4772550A} and tracks are reconstructed using ACTS~\cite{Ai:2021ghi}.%

\section{Dataset and Simulated Samples} \label{sec:data_and_samples}
This analysis uses data from $pp$~collisions at a center-of-mass energy $\sqrt{s} = 13.6~$TeV, provided by the LHC in 2022, 2023 and 2024. Events are triggered~\cite{FASER:2021cpr} by signals from the scintillator or calorimeter systems with a typical trigger rate of 1--2~kHz. This trigger rate is dominated by high-energy muons. To ensure high trigger efficiency, events that saturate the timing and first preshower scintillator layer are removed, which has a negligible effect on the signal yield. To reject non-collision backgrounds, only events consistent with stable beams and a colliding bunch at IP1 are selected. The probability of vetoing a signal event due to the presence of an uncorrelated beam-background muon in the same or neighboring bunch crossing is estimated using flux measurements to be less than 2 per mille for the total dataset. With the scintillator saturation requirements, our trigger efficiency is 100\% for the phase space of interest. The average detector deadtime of 2\% is accounted for in the luminosity. The combined dataset corresponds to an integrated luminosity of \invfb{177}, after data quality selections, based on ATLAS luminosity measurements and calibrations described in Refs.~\cite{Avoni:2018iuv,ATLAS-CONF-2019-021,ATL-DAPR-PUB-2025-001}. %

Monte Carlo (MC) signal samples are used to optimize selections and study signal yields. The dominant sources of dark photons from $pp$ collisions at IP1 for FASER are decays of SM mesons (primarily from $\pi^0$, $\eta$) and dark bremsstrahlung. EPOS-LHC~\cite{Pierog:2013ria} is used to model meson production, and the quasi-real approximation introduced in Ref.~\cite{Foroughi-Abari:2021zbm} with the splitting functions derived in Ref.~\cite{Foroughi-Abari:2024xlj} and the form factors of Ref.~\cite{Kling:2025udr} is used to model dark bremsstrahlung. Events are simulated using FORESEE~\cite{Kling:2021fwx,Kling:2025udr}. 
As in the previous Axion-Like-Particles search~\cite{FASER:2024bbl}, a method of parameterizing the efficiency was adopted for any $LLP \rightarrow e^+ e^-,\mu^+\mu^-,\pi^+\pi^-$ as a function of energy and decay radius, facilitating a more accurate statistical analysis and allowing the results to be reinterpreted for other models. Our simulation accounts for LLPs decaying within a 110~mm radius around the detector axis for the decay volume and full tracking spectrometer. Further details are provided in the Supplemental Material\SMfirst.

Data and simulation reconstruction largely follow the same procedure as in Refs.~\cite{FASER:2023tle,FASER:2024bbl} with significant improvements in performance and accuracy. The detector response is simulated with GEANT4~\cite{GEANT4:2002zbu} using a detailed geometry that includes passive material.

\section{Analysis Strategy and Event Selection} \label{sec:analysis}

Neutral LLPs pass through the upstream veto scintillators without depositing charge and then decay, leaving signals of charged particle pairs in the downstream scintillators and tracking stations. 
For $e^+e^-$ final states, this topology is coupled with TeV-scale calorimeter EM energy deposits. 
The first FASER dark photon search targeted this signal by requiring exactly two high-momentum tracks, which was the largest source of signal inefficiency~\cite{FASER:2023tle}: events were removed either for having more than two tracks (from EM showers or other interactions) or for being reconstructed with only a single track, which can occur when tracks from highly boosted decays have very small separation.
This analysis also had no sensitivity to dark photons decaying downstream of the decay volume, or to other final states, which deposit significantly less calorimeter energy.

\begin{figure*}
    \centering
    \includegraphics[width=0.9\linewidth]{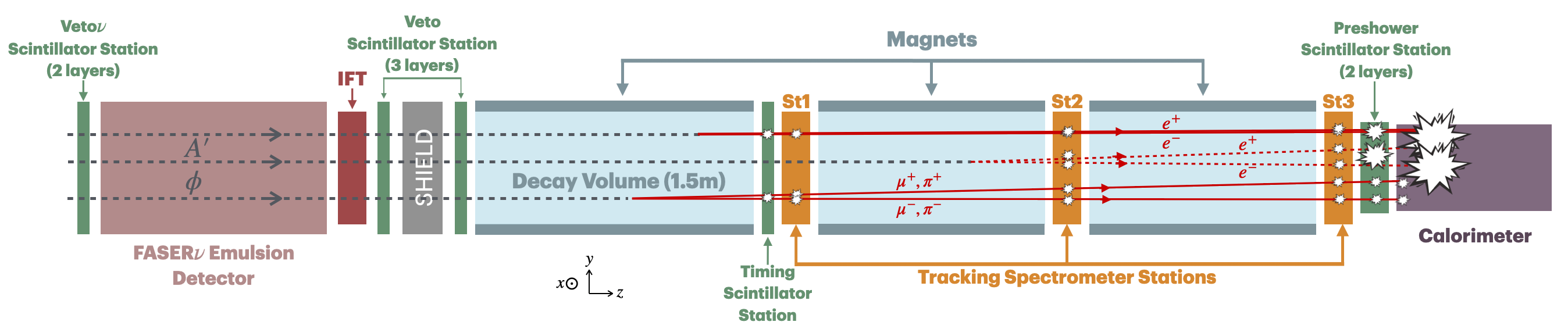}
    \caption{A sketch of the FASER detector showing three signal topologies accepted by the new analysis strategy. The top signal depicts two close-by tracks that would be reconstructed as a single track, and the middle signal depicts a dark photon decaying in the tracking spectrometer. The One-Plus Track SR is designed to maximize sensitivity to the dark photon decaying in the decay volume, and the Segment SR is designed to maximize acceptance for downstream decays. Also shown at the bottom is the Two Track SR, which is designed to search for pion and muon final states, such as from the decay of a dark scalar $\phi$. The sixth veto layer added in 2024 is not shown.}
    \label{fig:dark_photon_sketch}
\end{figure*}

To address these challenges, an analysis strategy consisting of three orthogonal signal regions (SRs) was developed and is described below. Example signals selected by each SR are sketched in \cref{fig:dark_photon_sketch}.

To avoid unconscious bias affecting the analysis, events with no signal in any veto scintillator and either exactly two tracks or calorimeter energy above 100~GeV are blinded, and the event selection and background estimation are finalized prior to studying the signal regions in our full dataset.

\textit{One-Plus Track Signal Region} ---
As in Ref.~\cite{FASER:2023tle}, events are required to have no signal in any veto scintillator, signals in the timing and preshower scintillators, and a calorimeter energy above 500~GeV. A good track is redefined as one with a track fit $\chi^2/\text{number of degrees of freedom}<25$, at least 12 hits, and momentum exceeding 100~GeV, the latter limiting track curvature to suppress non-fiducial backgrounds. 
A fiducial track has an extrapolated radius
$r<95$~mm at all scintillators and tracking stations. The requirement of
exactly two good fiducial tracks is relaxed to at least one.

\textit{Segment Signal Region} ---
This signal region targets dark photons decaying in the tracking spectrometer after the decay volume. We require exactly zero tracks and instead use charged particle signals from downstream $A' \rightarrow e^+e^-$ decays, which are partially reconstructed as track segments in individual tracking stations.
Decays between the first and second or second and third tracking stations are identified by requiring $\ge2$ track segments (each corresponding to a charged particle signal) in station 2 or station 3.  Fiducial requirements analogous to those of the One-Plus Track SR are imposed, requiring all segments to be within $r<95$~mm of the center of the detector. When a charged particle traverses a tracking station, a straight line segment is fitted through the layers of an individual tracking station and a segment angle is defined relative to the detector axis (z). The angle in the precision plane (y) is required to satisfy $|\theta_y|\le0.02$~radians, thus selecting segments aligned with the detector axis. We require no signal in the timing scintillator, which acts as an additional veto. Finally, the deposited calorimeter energy is required to exceed 500~GeV, as in the One-Plus Track SR. 

\textit{Two Track Signal Region} ---
This signal region is nearly identical to the signal region described in Ref.~\cite{FASER:2023tle}, with the same track-quality and momentum requirements as in the One-Plus Track SR. To enforce orthogonality and target $\mu^+\mu^-,\pi^+\pi^-$ final states, the calorimeter energy requirement is inverted to $<500~$GeV, and exactly two good fiducial tracks are required. 

As a result of these new signal regions the signal efficiency for dark photons decaying in FASER has increased by a factor of three to four relative to the selections used in Ref.~\cite{FASER:2023tle}. %

\begin{figure*}[tbp]
    \centering
    \includegraphics[width=\linewidth]{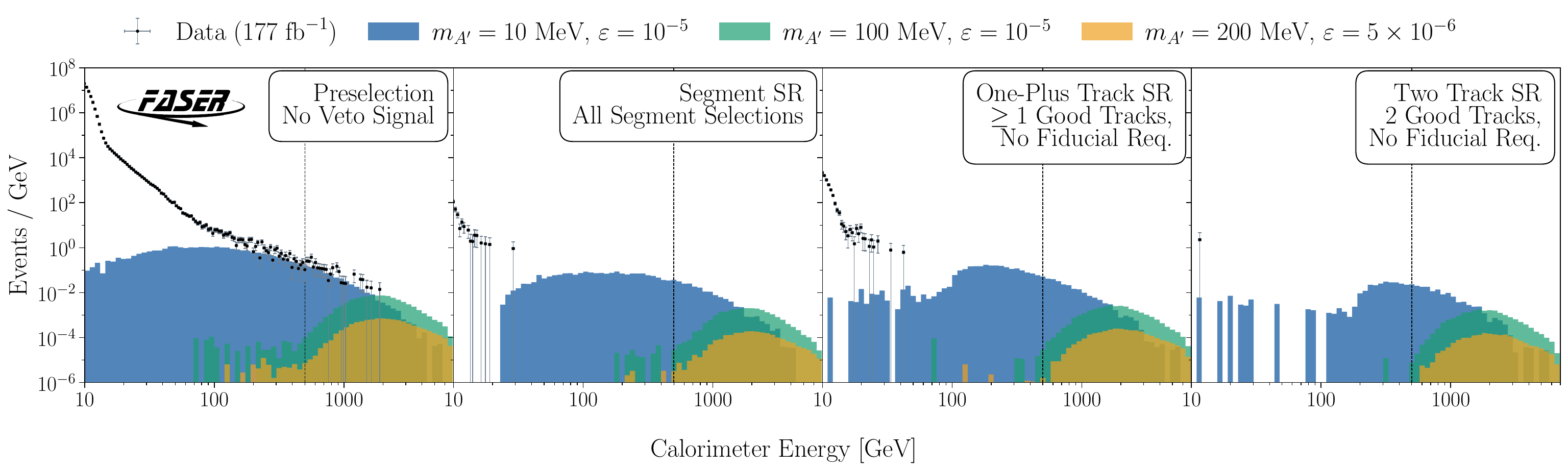}
    \caption{Calorimeter energy of FASER data and three dark photon signal samples. Left: events that have no veto signal and pass data quality requirements. Middle left: events passing all Segment SR selections prior to applying the calorimeter energy requirement. Middle right (right): events with at least one (exactly two) good tracks, before applying fiducial and calorimeter energy requirements. The dashed line marks the 500~GeV calorimeter energy requirement. No data events pass the energy requirement in the Segment or One-Plus Track selections, and all events in the Two Track selection fail the fiducial requirements.}
    \label{fig:darkphoton_data}
\end{figure*}

\section{Backgrounds} \label{sec:backgrounds}
The backgrounds considered are neutrino interactions, geometric muons, muon-induced neutral hadrons, veto inefficiency, cosmic rays and beam-1 backgrounds, as in Ref.~\cite{FASER:2023tle}. The quoted uncertainties include the detector and luminosity systematic uncertainties described below, combined in quadrature with the statistical uncertainty of the simulated samples in addition to source-specific uncertainties.

\textit{Neutrinos} --
FASER sees a large flux of high-energy neutrinos from IP1, which constitute an important background since neutrinos interacting in material downstream of the veto systems and upstream of the preshower do not leave any signal in the veto scintillators and can produce high-energy particles. The neutrino background is estimated from simulation using a realistic description of the detector, including non-active components, and flux predictions from Refs.~\cite{Kling:2021gos,FASER:2024ykc}. MC samples are generated with GENIE~\cite{Andreopoulos:2009rq,Andreopoulos:2015wxa}, corresponding to $100~\text{ab}^{-1}$ of neutrino interactions in the detector.
Following Ref.~\cite{FASER:2024ykc}, \texttt{EPOS-LHC}~\cite{Pierog:2013ria} and POWHEG+Pythia~\cite{Buonocore:2023kna,Alioli:2010xd,Bierlich:2022pfr} are used to obtain the central neutrino flux prediction, and the envelope of different generator predictions as a systematic uncertainty. This background is primarily suppressed by the energy and fiducial tracking requirements; after scaling to \invfb{177}, \otneutrino, \segneutrino, and \ttneutrino{} events are expected in the One-Plus Track, Segment, and Two Track SRs, respectively.%

\textit{Geometric Muons} --
Muons produced in LHC collisions can scatter through the rock and enter FASER from below, the side, or above, missing the veto systems, and may then interact or radiate to either deposit large energy in the calorimeter or leave exactly two tracks in an event. This background is estimated with simulation using input distributions derived from data: events with tracks extrapolated to the edges of the front veto scintillator are used to generate an MC sample of geometric muons, which is validated against all three years of data. An upper bound on the percentage of these muons that may deposit large energy in the calorimeter is estimated from a separate MC sample of muons arriving directly from IP1, with energy distribution derived from FLUKA simulations~\cite{Ferrari:2005zk,Battistoni:2015epi,Bohlen:2014buj}. The systematic uncertainty is estimated by comparing control regions in data with simulation, combined with the detector uncertainties described below. This background is only relevant for the Segment SR; fiducial requirements entirely eliminate this background in the One-Plus Track and Two Track SRs. The total contribution of this background source for the Segment SR is \seggm{} events.%

\textit{Negligible Backgrounds} --
Muon-induced production of neutral hadrons in the rock upstream of FASER, which can leave tracks or track segments while passing veto requirements, was studied with dedicated samples corresponding to \invfb{500} of muon interactions using muon spectra from FLUKA simulations~\cite{Ferrari:2005zk,Battistoni:2015epi,Bohlen:2014buj}; no events survive the veto and energy requirements since the parent muon must stop or scatter away before reaching the FASER$\nu$ veto scintillator and then the  neutral hadron must traverse the eight interaction lengths of tungsten in FASER$\nu$. 
The veto inefficiency is measured using the $\mathcal{O}(10^9)$ muons in the
dataset, yielding $\sim10^{-4}$ ($\sim10^{-5}$) per Veto$\nu$ (Veto) layer and a combined inefficiency below $10^{-23}$ for fiducial charged particles. 
Cosmic rays are studied in $\sim$1900~hours of data with no colliding bunches. No events passing our tracking or segment requirements are observed.
Lastly, contributions from backgrounds arising from the beam incoming to IP1 (beam 1) are considered. Beam-1 interactions can lead to boosted particles entering FASER from the unshielded direction. These were isolated in data with bunch timing requirements, and no events with large energy or reconstructed tracks were observed. 

\section{Systematic Uncertainties} \label{sec:systematics}
Various sources of systematic uncertainties are considered and apply to both background estimates and signal yields. 
Two sources pertaining to signal samples dominate the uncertainties in the One-Plus Track and Segment SRs. 
The first arises from uncertainties on the forward flux of mesons, obtained by using the spread from signal generators \texttt{EPOS-LHC}~\cite{Pierog:2013ria}, \texttt{SIBYLL 2.3d}~\cite{Riehn:2019jet}, \texttt{QGSJET 2.04}~\cite{Ostapchenko:2010vb}, and a dedicated forward physics tune of \texttt{Pythia 8.3}~\cite{Fieg:2023kld}, where \texttt{EPOS-LHC} is taken as nominal.
The second arises from flux uncertainties in bremsstrahlung production for which we use the quasi-real-approximation~\cite{Foroughi-Abari:2021zbm} with the splitting functions from Ref.~\cite{Foroughi-Abari:2024xlj} and form factor model 1 from Ref.~\cite{Kling:2025udr}, where the systematic uncertainty is estimated by varying the parameter $\Lambda_p$ (used in a kinematic filter to avoid strongly off-shell protons) from 1 to 2~GeV. %
Both are included in the fit as independent nuisance parameters, evaluated separately at each mass and coupling point and in each SR from the variations around the nominal yield. \cref{tab:systematic_summary} gives mean values over mass and coupling points with more than 0.01 expected events in each SR. Systematic uncertainties from neglecting spin correlations are ignored, as this is a negligible effect for FASER~\cite{Feng:2025gji}.

The luminosity uncertainty, provided by ATLAS, is calculated to be $1.9\%$~\cite{ATL-DAPR-PUB-2025-001}. 
All other uncertainties arise from the modeling of the detector response in MC simulations. 
The studies detailed in Refs.~\cite{FASER:2023tle,FASER:2024bbl} were largely repeated with an improved reconstruction software framework. 
The systematic uncertainties from the scintillators are negligible and the uncertainty on the calorimeter energy scale has been reduced from 6\% in Ref.~\cite{FASER:2023tle} to 5.5\% following an improved test-beam calibration. 
Systematic uncertainties related to track reconstruction were reevaluated: the uncertainty on the single-track reconstruction efficiency was found to be $0.5\%$. The two-track efficiency agrees between data and simulation within statistical precision, so no additional uncertainty is assigned. All uncertainties with a measurable effect on the signal yield, including the 5\% momentum scale and resolution, are included in the fit.
The systematic uncertainty on the efficiency for reconstructing  $\ge2$ track segments was studied by comparing MC samples with data, imposing minimal requirements on the number of fiducial space points~\cite{FASER:2021ljd} in a given tracking station, as these are highly correlated with the number of reconstructed track segments.
This results in a systematic uncertainty of $0.3\%$. The results are summarized in \cref{tab:systematic_summary}.

\begin{table}[tbp]
    \caption{Systematic uncertainties on the dark photon signal yield and their mean effect on the yield in each SR. Values for the other models are given in the Supplemental Material\SM.}
    \label{tab:systematic_summary}
    \centering
    \setlength{\tabcolsep}{2.9pt}
    \begin{tabular}{@{} l c c c c @{}}
    \toprule
           &       & One-Plus &         & Two   \\
    Source & Value & Track    & Segment & Track \\
    \midrule
    Meson production    & --    & 16\%  & 17\%  & 15\%     \\
    Dark bremsstrahlung & --    & 18\%  & 17\%  & $<$1\%   \\
    Calorimeter scale   & 5.5\% & 4\%   & 3\%   & 20\%     \\
    Luminosity          & 1.9\% & 1.9\% & 1.9\% & 1.9\%    \\
    Track efficiency    & 0.5\% & 0.5\% & --    & 0.5\%    \\
    Segment efficiency  & 0.3\% & --    & 0.3\% & --       \\
    Momentum scale      & 5\%   & 0.4\%         & --    & 10\%     \\
    Momentum resolution & 5\%   & $<$0.1\%      & --    & 0.3\%    \\
    \bottomrule
    \end{tabular}
\end{table}

\section{Statistical Analysis and Results} \label{sec:results}

\begin{figure}[tbp]
    \centering
    \includegraphics[width=0.99\linewidth]{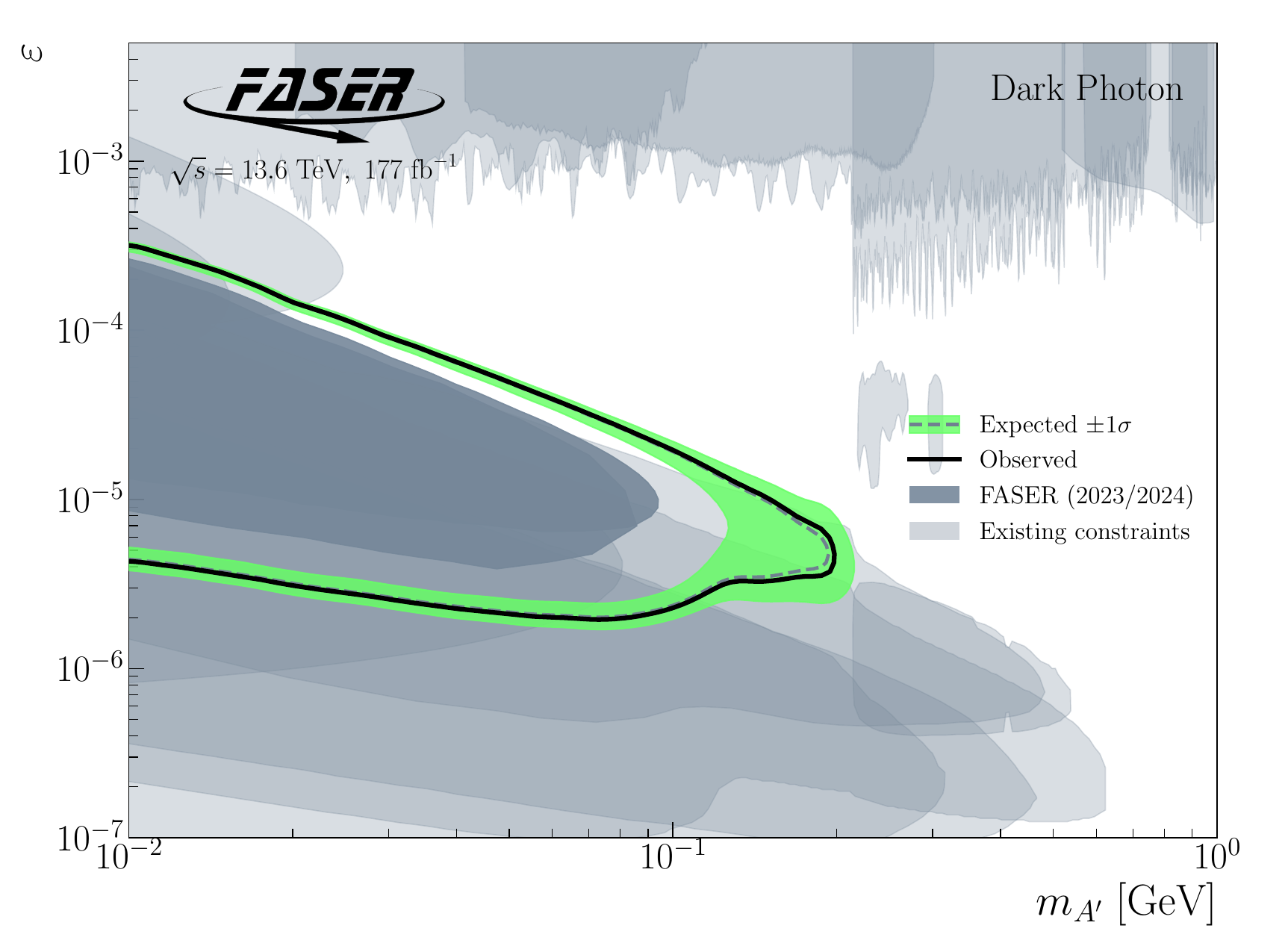}\hfill
    \caption{90\% exclusion contours using the combination of all signal regions with all systematic uncertainties for dark photons. Existing constraints are shown in light gray: BaBar~\cite{BaBar:2014zli}, KLOE~\cite{KLOE-2:2018kqf}, A1~\cite{Merkel:2014avp}, NA48/2~\cite{NA482:2015wmo}, NA64~\cite{NA64:2019auh}, NA62~\cite{NA62:2023qyn,NA62:2023nhs}, LHCb~\cite{LHCb:2019vmc}, and the E137~\cite{Bjorken:1988as}, Orsay~\cite{Davier:1989wz}, NuCal~\cite{Blumlein:1991xh}, and CHARM beam dumps as reinterpreted in Refs.~\cite{Andreas:2012mt,Blumlein:2011mv,Blumlein:2013cua,Gninenko:2012eq}, largely as compiled in Ref.~\cite{Kling:2021fwx}. E141~\cite{Riordan:1987aw} constraints are from the updated analysis of Ref.~\cite{Celentano:2026gkd}. Previous FASER results~\cite{FASER:2023tle,FASER:2024bbl} are shown in dark gray. The references for E137, E141, Orsay, and NuCal contours use 95\% CL and the A1 contour at $2\sigma$. All other constraints are at 90\% CL.}
    \label{fig:darkphoton_final}
\end{figure}

Shown in \cref{fig:darkphoton_data} is the calorimeter energy of events from data and three representative signal models at different stages of the signal region selections. Since zero events pass the full SR selections, the distributions shown have looser selections to demonstrate no data events lie close to the final selections in any SR. After applying the full set of signal selections, zero events are observed in all three regions, which is compatible with background estimates. A statistical combination of the three signal regions is performed using a profile likelihood approach with the \texttt{HistFitter} statistical analysis framework~\cite{Baak:2014wma}. The $\mathrm{CL}_s$ method~\cite{Read:451614,Read:2002hq,Cowan:2010js} is used to evaluate the exclusions at a 90\% confidence level. %
Uncertainties from common sources are treated as fully correlated. The luminosity, calorimeter energy scale, neutrino flux, and signal flux (meson and dark bremsstrahlung) uncertainties are each described by a single nuisance parameter across all three SRs, and the calorimeter energy scale parameter is shared between signal and backgrounds. Track reconstruction and track momentum uncertainties are correlated between track-based SRs, while MC statistical uncertainties are uncorrelated between SRs.

As presented in \cref{fig:darkphoton_final}, dark photons with masses $m_{A'}\sim10\text{--}200~\text{MeV}$ and couplings $\varepsilon\sim2\times10^{-6}\text{--}3\times10^{-4}$ are excluded by this analysis; for
$\varepsilon \sim 10^{-5}\text{--}10^{-4}$ and $m_{A'}\sim15\text{--}155~\text{MeV}$ these constraints are world-leading. The One-Plus Track and Segment SRs drive this sensitivity, together containing 96\% of the expected signal in the excluded region.

The same null result constrains other light feebly interacting states. In the End Matter, results are further interpreted for $U(1)_{B-L}$ gauge bosons, dark Higgs bosons, dark photons produced in dark Higgs decays, an up-philic scalar, and a protophobic gauge boson.
Tabulated results, including the exclusion limits, are provided in the HEPData record for this analysis~\cite{hepdata.183397}.

\section{Conclusions} \label{sec:conclusions}

A search for dark photons and other long-lived particles decaying to charged particle pairs using \invfb{177} of data collected by the FASER experiment has been presented. Relative to the previous analysis, the dataset is $6.6$ times larger and three orthogonal signal regions extend sensitivity to decays throughout the detector and, for the first time, to non-electron charged particle final states. No events are observed, with expected backgrounds totaling no more than 0.05 events in every signal region. FASER sets world-leading constraints on dark photons with couplings $\varepsilon \sim 10^{-5}\text{--}10^{-4}$ and
masses $\sim15\text{--}155~\text{MeV}$.  Results for other models, connections to thermal-relic dark matter and parameterized efficiencies are discussed in the End Matter and Supplemental Material\SM.

\section*{Acknowledgments}
\label{sec:Acknowledgments}
We thank CERN for the excellent performance of the LHC and the technical and administrative staff members at all FASER institutions for their contributions to the success of the FASER experiment. We thank the ATLAS Collaboration for providing us with accurate luminosity estimates for the Run 3 LHC $pp$ collision data. We also acknowledge the ATLAS Collaboration software, Athena, on which FASER’s offline software system is based and the ACTS tracking software framework. We also thank the CERN STI group for providing detailed \texttt{FLUKA} simulations of the muon fluence along the LOS.

This work was supported in part by 
Heising-Simons Foundation Grant Nos.~2020-1840 and 2026-6596, Simons Foundation Grant No.~MPS-T-MPS-00030787, 
JSPS KAKENHI Grant Nos.~19H01909, 22H01233, 23K22504,
23H00103,  
23KK0251, 23K20234, and 26H02049,
JST FOREST Grant No.~JPMJFR256O,
the 2026 Inamori Accelerate Research Grant Program of the Inamori Foundation,
the Mitsubishi Foundation (Young Researcher Grant),
the Foundation of Kinoshita Memorial Enterprise,
the SENTAN-Q program of Kyushu University,
ERC Advanced Grant No.~101267114,
DFG Grant Nos.~SCHO~1527/13-1,
KL~3880/1-1,
and KL~3880/2-1,
UK STFC Grants UKRI12647 
Studentship Projects 2907451 and 
2930846 and ST-Z510142-1,  
ST/X508445/1, and John Adams Institute Training Grant, 
Royal Society Grant No.~URF$\backslash$R$\backslash$251032, 
Leverhulme Trust Grant No.~RPG-2026-156, 
Israel Science Foundation Grant No.~1928/25,
National Natural Science Foundation of China Grant No.~W2511007, 
the Tsinghua University Initiative Scientific Research Program, 
the Swiss National Science Foundation,
and the UK Research and Innovation (UKRI) / Science and Technology Funding Council (STFC).

\bibliographystyle{utphys}
\bibliography{references_collaboration_only}

\begin{center}
    \large{\textbf{End Matter}}
\end{center}

\textit{Additional Model Interpretations} ---
The parameterized signal efficiencies provided in the Supplemental Material\SM{} allow the null result to constrain other models; here we present five. Signal yields are computed with \texttt{FORESEE}~\cite{Kling:2021fwx}, and 90\% CL exclusion contours are derived with the statistical procedure of the main text, combining all signal regions with all systematic uncertainties. %

\begin{figure}[!htb]
    \centering
    \includegraphics[width=0.98\linewidth]{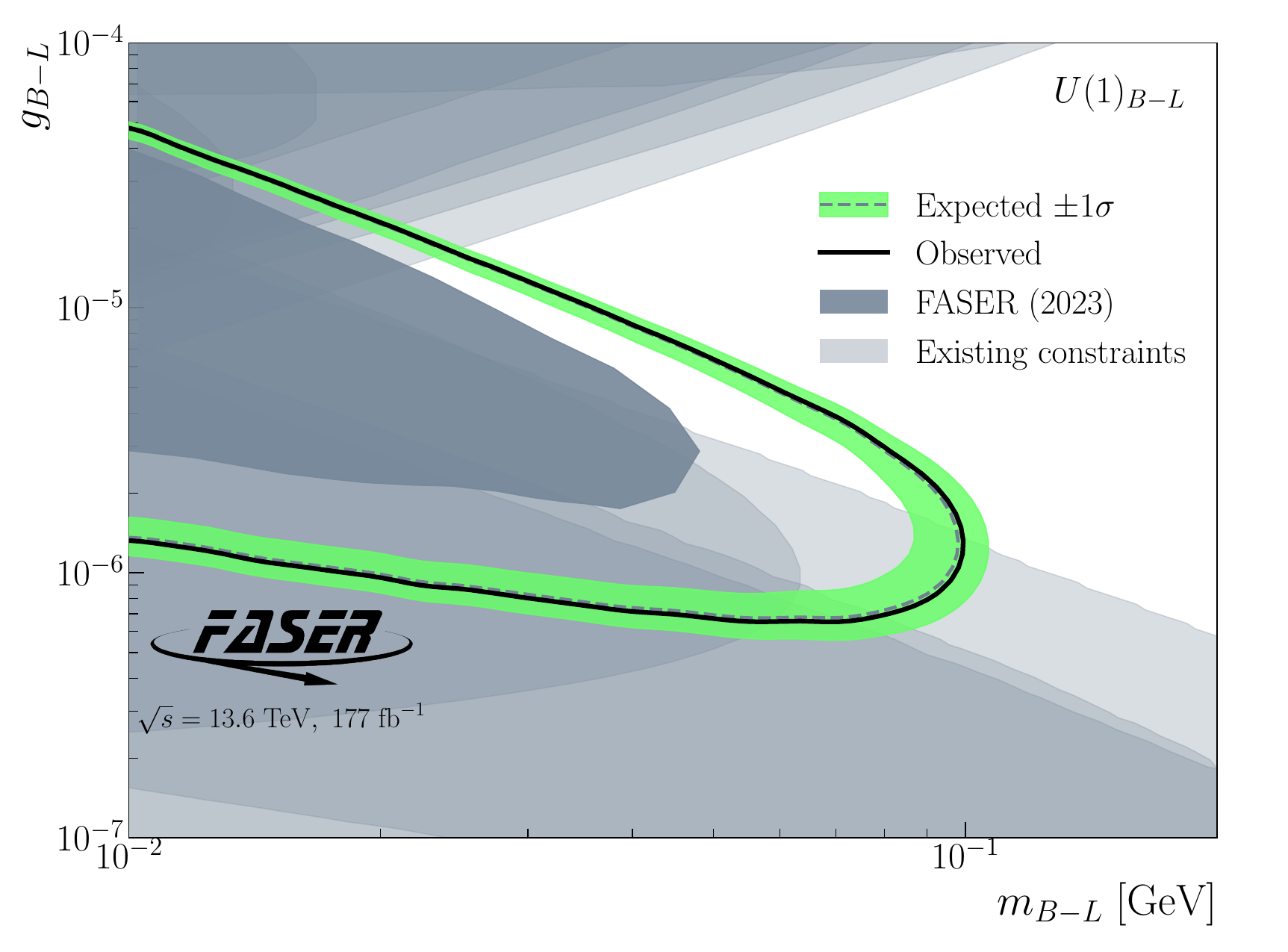}\hfill
    \caption{Exclusion contours for $B\!-\!L$ gauge bosons with existing constraints from Refs.~\cite{Davier:1989wz,Andreas:2012mt,Blumlein:2013cua, Ilten:2018crw,NA64:2022yly,NA64:2026zjq}. Our previous result~\cite{FASER:2023tle} is shown as a filled dark gray region.}
    \label{fig:bminusL_final}
\end{figure}

\textit{$B\!-\!L$ Gauge Bosons} ---
Gauging the accidental $U(1)_{B-L}$ symmetry of the SM~\cite{Davidson:1978pm,Marshak:1979fm} predicts a new gauge boson $A'_{B-L}$ that couples to each SM fermion with strength $g_{B-L}\,Q_{B-L}$, where $Q_{B-L}=1/3$ for quarks and $-1$ for leptons, including neutrinos. Unlike the dark photon coupling $\varepsilon e$, $g_{B-L}$ does not include a factor of the electric charge $e$. For masses in the MeV to GeV range and small gauge couplings, these gauge bosons could be similarly produced at IP1 (through the same mechanism as dark photons) and travel hundreds of meters before decaying to SM particles with $B\!-\!L$ charge~\cite{Bauer:2018onh,FASER:2018eoc}. Invisible decays to SM neutrinos reduce the branching fraction to visible charged-particle final states; we assume no other invisible final states. In the parameter space relevant for this search the principal experimental signatures are $e^+e^-$ pairs. As shown in \cref{fig:bminusL_final}, this analysis sets world-leading constraints for $g_{B-L}\sim2\times10^{-6}\text{--}2\times10^{-5}$ for $m_{A'_{B-L}}\sim20\text{--}100$~MeV. Here the One-Plus Track and Segment SRs provide the dominant sensitivity. 

\begin{figure}[!htb]
    \centering
    \includegraphics[width=0.98\linewidth]{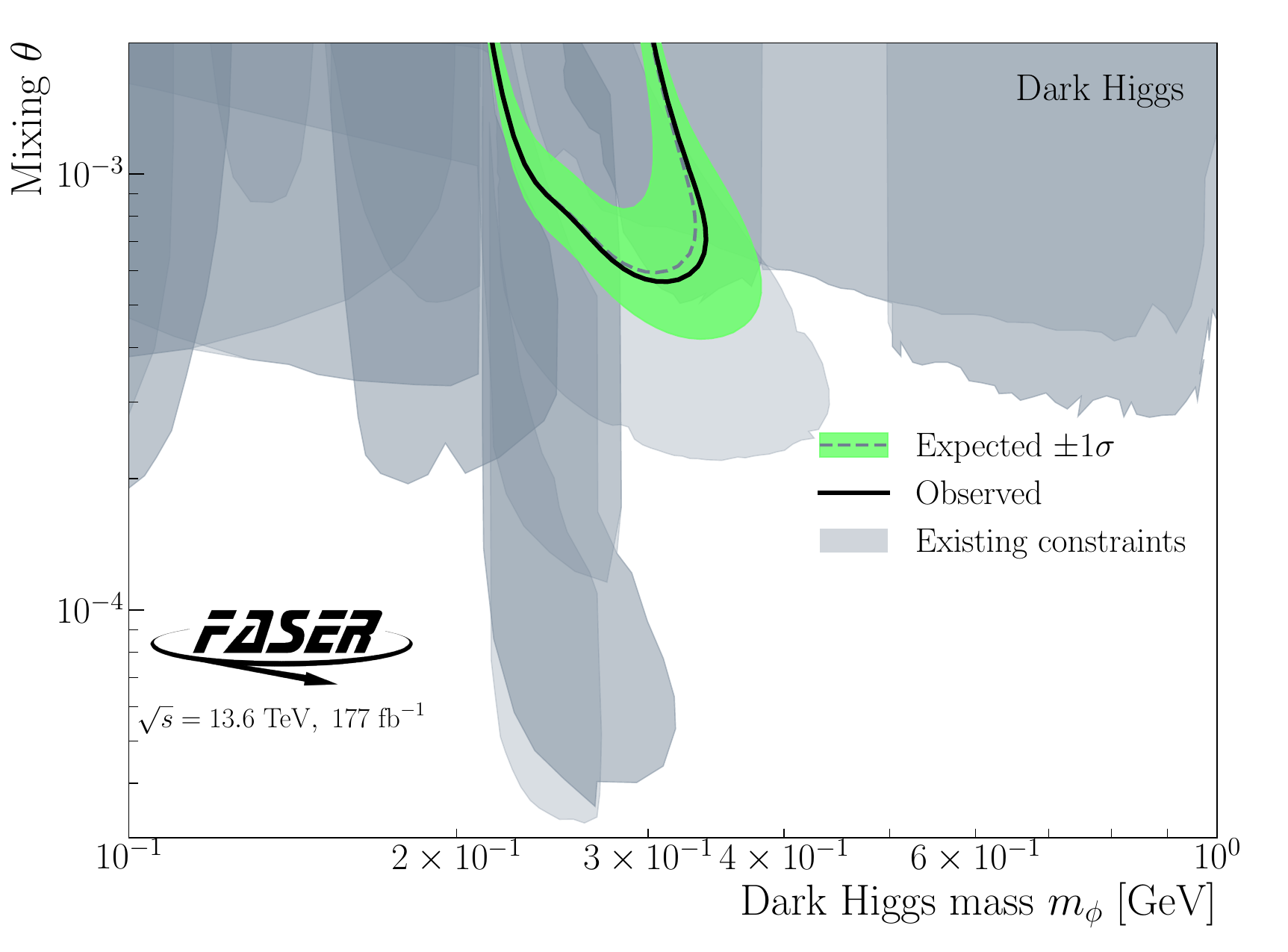}\hfill
    \caption{Exclusion contours for dark Higgs bosons, with exclusions from Refs.~\cite{NA62:2020pwi, NA62:2020xlg, BNL-E949:2009dza, LHCb:2015nkv, LHCb:2016awg, Winkler:2018qyg,Foroughi-Abari:2020gju,MicroBooNE:2021sov, ICARUS:2024oqb, NA62:2025upx}.}
    \label{fig:darkhiggs_final}
\end{figure}

\textit{Dark Higgs Bosons} ---
The scalar portal introduces a dark Higgs boson $\phi$ coupled to the SM Higgs~\cite{FASER:2018eoc}. We consider the minimal Higgs-portal benchmark in which a light scalar $\phi$ mixes with the SM Higgs boson by an angle $\theta$ with a negligible $h\phi\phi$ trilinear coupling. The model is therefore parameterized by $m_\phi$ and $\theta$. For FASER, $\phi$ is produced predominantly through the rare decay $B\rightarrow X_s \phi$ whose branching fraction is proportional to $\theta^2$~\cite{Feng:2017vli,Grinstein:1988yu,Chivukula:1988gp}. Contributions from kaon decays, which can be relevant for $m_\phi < m_K -m_\pi$~\cite{Feng:2017vli}, are conservatively neglected. In the minimal case the scalar decays into the heaviest kinematically accessible SM states. For FASER, the principal signatures are $\phi\rightarrow\pi^+\pi^-$ and $\phi\rightarrow\mu^+\mu^-$. The resulting 90\% confidence-level exclusion is shown in \cref{fig:darkhiggs_final}. Because the present sensitivity is limited by the forward acceptance and integrated luminosity, no previously unconstrained parameter space is excluded for this benchmark. Here the Two Track SR provides the dominant sensitivity. 

\begin{figure}[!htb]
    \centering
    \includegraphics[width=0.98\linewidth]{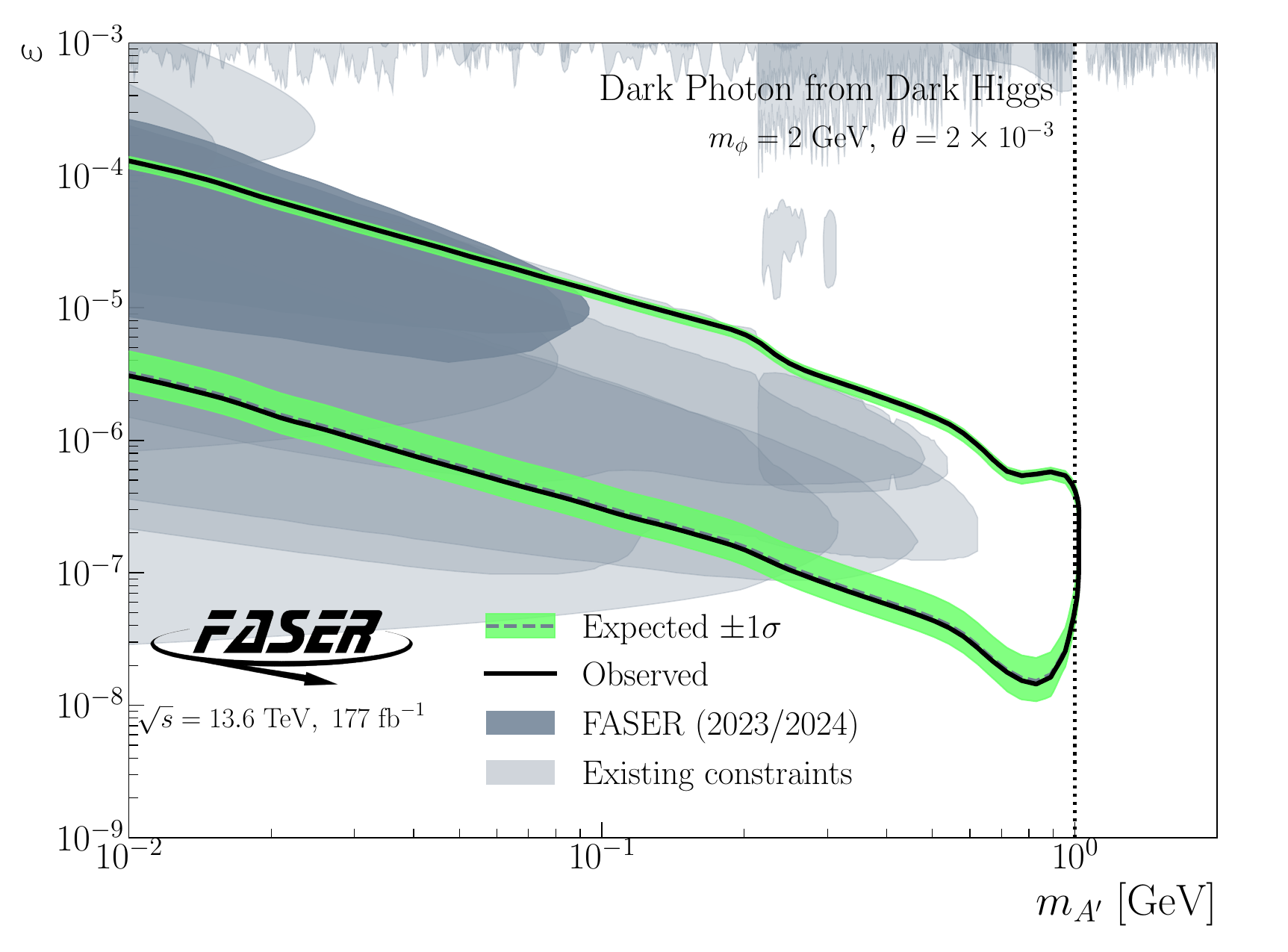}\hfill
    \caption{Exclusion contours for dark photons produced in dark Higgs decays. The dotted gray line indicates the kinematic limit  ($m_{A'} = m_\phi/2 = 1$~GeV) on the model for these given parameters. Other constraints are as described in \cref{fig:darkphoton_final}.}
    \label{fig:darkhiggs_darkphoton_final}
\end{figure}

\textit{Dark Photons from Dark-Higgs Decays} ---
If the dark $U(1)$ symmetry is spontaneously broken by the vacuum expectation value of a scalar $\phi$, the resulting gauge interaction permits the decay $\phi\rightarrow A' A'$, while mixing between  $\phi$ and the SM Higgs boson allows $\phi$ to be produced in rare $B$-meson decays~\cite{Raggi:2015yfk,Feng:2017vli, Araki:2020wkq, Araki:2024uad}. We consider the benchmark $m_\phi=2$~GeV and $\theta=2\times10^{-3}$, assume $\mathcal{B}(\phi\rightarrow A'A') =1$ and treat the $\phi$ decay as prompt. The $A'$ production rate is therefore set by $\phi$ production rather than by $\varepsilon$, which still determines the $A'$ lifetime. We include the on-shell decay $\phi \rightarrow A' A'$, requiring  $m_{A'} < m_\phi / 2$, with each $A'$ decaying visibly through kinetic mixing. All three signal regions contribute across the parameter space.  As shown in \cref{fig:darkhiggs_darkphoton_final}, we exclude couplings $\varepsilon \sim 2\times10^{-8}\text{--}2\times10^{-6}$ for masses $m_{A'} \sim 0.3\text{--}1$~GeV, significantly extending the reach of the direct-production search towards smaller couplings and larger masses. 

\begin{figure}[!htb]
    \centering
    \includegraphics[width=0.98\linewidth]{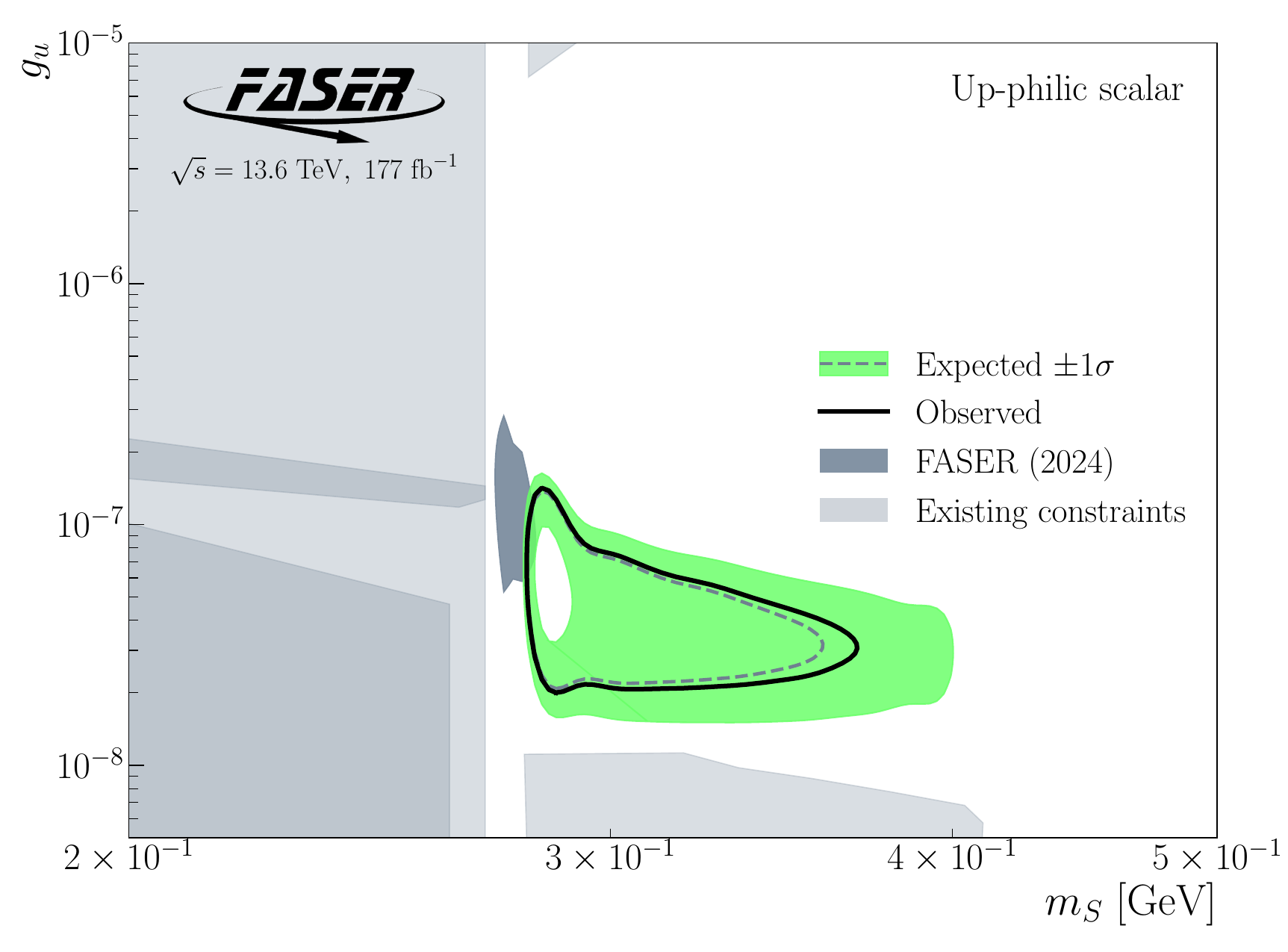}\hfill
    \caption{Exclusion contours for up-philic scalars, with previous exclusions from Refs.~\cite{CHARM:1985anb,Bjorken:1988as,A2atMAMI:2014zdf,Batell:2017kty,Kling:2021fwx} shown in gray. Previous FASER results~\cite{FASER:2024bbl} are shaded dark gray.} 
    \label{fig:upphilic_final}
\end{figure}

\textit{Up-philic Scalar} ---
We consider a scalar $S$ that couples predominantly to up quarks with coupling $g_u$, with its direct couplings to other SM fermions taken to vanish; such a scalar evades flavor-changing constraints from $B$- and $K$-meson decays while retaining large production rates in $pp$ collisions~\cite{Batell:2017kty,Batell:2018fqo,Kling:2022uzy}. We further assume that $S$ has no kinematically accessible invisible decay modes so that the production rate, lifetime, and visible branching fractions are determined by the scalar mass $m_S$ and coupling $g_u$. At IP1 $S$ is produced in rare meson decays $\eta, \eta' \to \pi^0 S$~\cite{Kling:2021fwx}, and for $m_S > 2m_{\pi^\pm}$ it decays visibly to $\pi^+\pi^-$. The meson-production and hadronic-decay rates are  evaluated using FORESEE~\cite{Kling:2021fwx}. While our previous search in photonic final states constrained the $S \to \pi^0\pi^0$ and $S \to \gamma\gamma$ modes~\cite{FASER:2024bbl}, this analysis allows FASER to gain sensitivity to $S \to \pi^+\pi^-$. As shown in \cref{fig:upphilic_final}, we exclude couplings $g_u \sim 10^{-8}\text{--}10^{-7}$ for masses $m_S\sim0.3\text{--}0.4$~GeV, providing the first constraints in this region of parameter space. Here the One-Plus Track and Segment SRs combined contribute about as much as the Two Track SR.

\begin{figure}[!htb]
    \centering
    \includegraphics[width=0.98\linewidth]{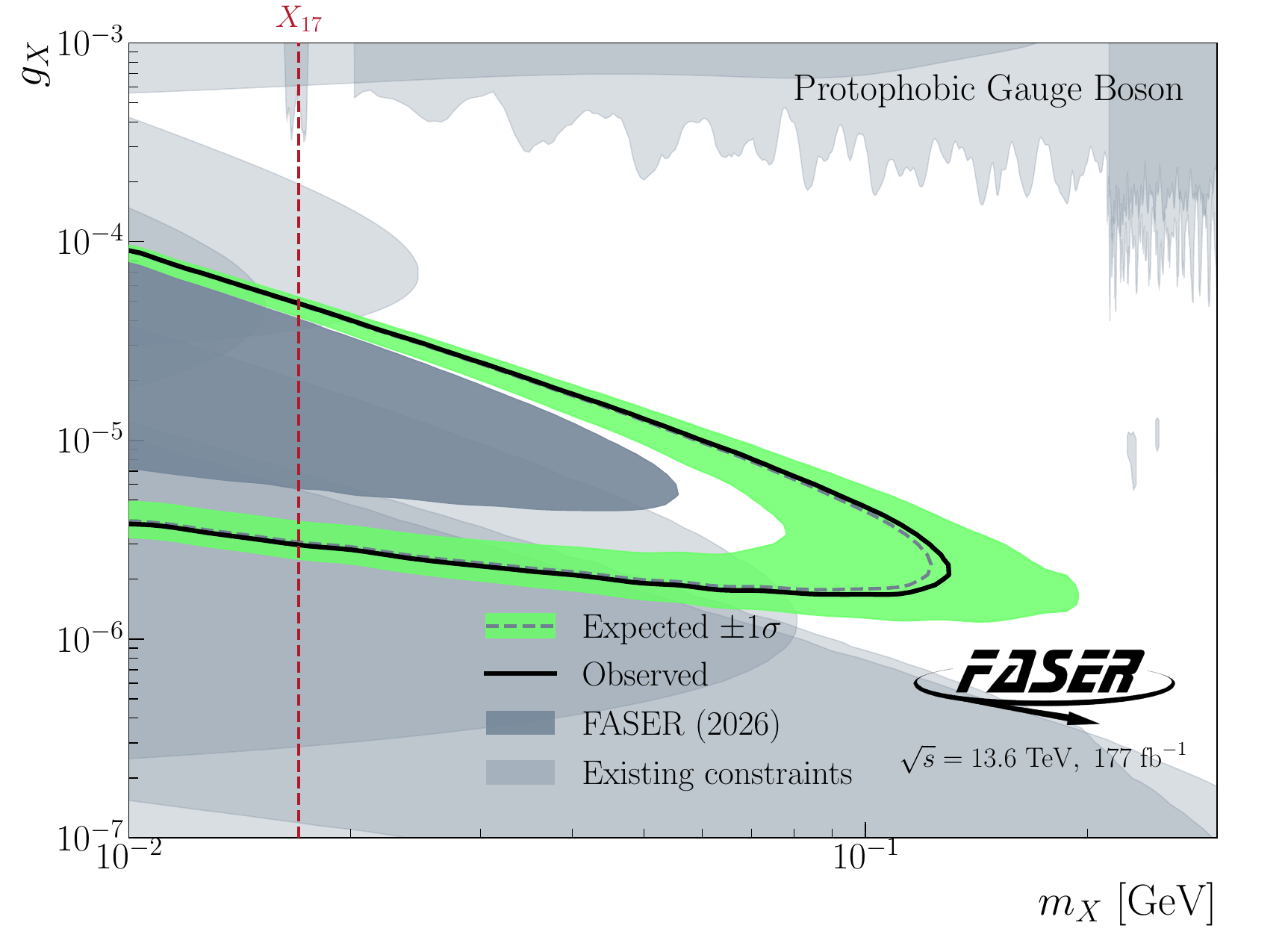}\hfill
    \caption{Exclusion contours for protophobic gauge bosons, with previous exclusions from Refs.~\cite{BaBar:2014zli,LHCb:2019vmc,NA64:2019auh,Anastasi:2015qla,CHARM:1985anb,Bjorken:1988as,Davier:1989wz,PADME:2025dla} shown in light gray. Also shown are updated E141~\cite{Riordan:1987aw} constraints from the analysis of Ref.~\cite{Celentano:2026gkd}. The previous FASER exclusion for this model~\cite{FASER:2026gkd}, from a combination of the searches in Refs.~\cite{FASER:2023tle,FASER:2024bbl}, is shown in dark gray. Shown in red dashed is the mass of the hypothesized $X_{17}$ particle.} 
    \label{fig:protophobic_final}
\end{figure}

\textit{Protophobic Gauge Bosons} ---
The ATOMKI collaboration observed an unexpected excess in the opening angle and invariant mass distributions of $e^+e^-$ pairs produced in transitions of excited states of $^8$Be,  $^4$He, and $^{12}$C~\cite{Krasznahorkay:2015iga,Krasznahorkay:2021joi,Krasznahorkay:2022pxs}. Results from PADME~\cite{PADME:2025dla} show a mild excess consistent with this interpretation. These results can be interpreted as the production of a new gauge boson $X$ with mass $\sim17$~MeV, commonly referred to as $X_{17}$. We consider such a vector boson that couples to each SM fermion with strength $g_X\,Q_X$, following the conventions of Ref.~\cite{Kling:2025udr}: the protophobic charges are $Q_X=-1/3$ for $u$ quarks, $+2/3$ for $d$ and $s$ quarks, $-1$ for charged leptons, and $0$ for neutrinos, so that the proton charge vanishes and the neutron charge is $1$. As for $B\!-\!L$, $g_X$ does not include a factor of $e$. This charge assignment suppresses $\pi^0 \rightarrow X \gamma$ making $\eta \rightarrow X \gamma$ the dominant meson-decay production channel. Despite the vanishing proton charge, nonzero time-like form factors $F_{1,2}(q^2)$ make proton bremsstrahlung the dominant source in the FASER acceptance~\cite{Kling:2025udr}. We include it, meson decays, and the subleading neutron bremsstrahlung in the TAN absorbers~\cite{Kling:2025udr}, which extends the exclusion at the largest masses. The $X$ decays to $e^+e^-$. Recent work~\cite{Celentano:2026gkd} weakened the original E141 constraints~\cite{Riordan:1987aw}, reopening a window at 17~MeV with $g_X \approx (2\text{--}4)\times10^{-5}$ that has since been excluded by a reinterpretation of earlier FASER searches~\cite{FASER:2026gkd}. This result confirms this exclusion with the \invfb{177} dataset and excludes new parameter space for $m_X \approx 20$--$130$~MeV, as shown in \cref{fig:protophobic_final}. Here the sensitivity is dominated by the One-Plus Track and Segment SRs. A second window at larger couplings, $g_X \approx (2\text{--}5)\times10^{-4}$ between the NA64 and PADME exclusions, remains open, since $X$ bosons with such couplings decay before reaching FASER.

\clearpage
\onecolumngrid
\setcounter{figure}{0}
\setcounter{table}{0}
\setcounter{equation}{0}
\renewcommand{\thefigure}{S\arabic{figure}}
\renewcommand{\thetable}{S\arabic{table}}
\renewcommand{\theequation}{S\arabic{equation}}
\renewcommand{\theHfigure}{S\arabic{figure}}
\renewcommand{\theHtable}{S\arabic{table}}
\renewcommand{\theHequation}{S\arabic{equation}}
\begin{center}
    \large{\textbf{Supplemental Material}}
\end{center}

\section*{Connections to Dark Matter}
\label{sec:dark_matter}

One important motivation for searching for LLPs is that they could be mediators between SM and DM particles. If DM acquires its abundance through thermal freeze-out mediated by the dark photon, the observed relic density, $\Omega_{\text{DM}} h^2 \simeq 0.120$~\cite{Planck:2018vyg}, can be obtained for sub-GeV to GeV scale masses and small couplings, that is, in the region of parameter space where FASER has sensitivity~\cite{Boehm:2003hm,Pospelov:2007mp,Feng:2008ya}.  

To provide a concrete example, one can consider the case where all of the DM is in the form of a complex scalar $\chi$ that couples to the dark photon $A'$. The dark photon's interactions are, then, given by
\begin{equation}
    \mathcal{L}_{\rm int} = -A'_\mu \left( \varepsilon e J_{\rm EM}^\mu + g_D J_D^\mu \right)\, , 
\end{equation}
where $J_{\rm EM}^\mu = \sum_f Q_f \bar f \gamma^\mu f$ is the SM EM current, $J_D^\mu = i (\chi^* \partial^\mu \chi - \chi\, \partial^\mu \chi^* )$ is the dark sector current, and $g_D \equiv \sqrt{4 \pi \alpha_D}$ is the dark sector coupling.  The relic target is calculated by solving the Boltzmann equation with the thermally-averaged annihilation cross section.  The analysis is confined to the intermediate mass regime $m_{A'}/2 < m_{\chi} < m_{A'}$, where $A' \to \chi \chi^*$ is closed, ensuring that dark photons decay visibly, and $\chi \chi^* \to A' A'$ is kinematically forbidden at low temperatures, so the relic abundance is determined by the annihilation processes $\chi\chi^* \to A'^* \to f\bar{f}$ for SM final states $f$. Hadronic final states are included via the measured $R$ ratio~\cite{Krnjaic:2025noj}, and both $\chi$ and $\chi^*$ contribute to the DM relic abundance.

Under these assumptions, bounds from direct detection experiments become relevant. Bounds from DM--electron scattering are often quoted in terms of the reference cross section $\overline{\sigma}_e = 16\pi \mu_{\chi e}^2 \alpha \varepsilon^2 \alpha_D/m_{A'}^4$~\cite{Essig:2011nj} in the heavy mediator limit ($F_{\text{DM}}=1$), where $\mu_{\chi e}$ is the reduced mass.  These constraints can be converted into bounds in the $(m_{A'},\varepsilon)$ plane by choosing values for $\alpha_D$ and the mass ratio $m_{\chi}/m_{A'}$. Searches for DM scattering on nuclei using the Migdal effect~\cite{Ibe:2017yqa} can also be recast by rescaling these bounds by $(A/Z)^2$ to account for the proton-only coupling of the dark photon~\cite{Essig:2011nj,Feng:2011vu}. 

In \cref{fig:darkphoton_dd} the latest bounds from direct detection experiments~\cite{DAMIC-M:2025luv,DarkSide:2022knj,XENON:2026gxb,PandaX:2023xgl,XENON:2019zpr,DarkSide:2022dhx} are shown for fixed $\alpha_D = 0.1$ and $m_\chi / m_{A'} = 0.51$. Over the mass range shown, DM--electron scattering and DM--nucleus scattering via the Migdal effect provide the relevant constraints. Limits from elastic nuclear recoils are either weaker than these constraints or coincide with them. The results presented here in \MainFigDP{} are also shown. Below the relic target line, DM is overabundant in standard cosmology. Along the relic target line, previous beam dump and FASER searches exclude $m_{A'} \alt 58~\mev$, and direct detection searches exclude $m_{A'} \agt 80$~MeV, except in narrow windows near hadronic resonances. The FASER search results of this study exclude $m_{A'} \alt 67~\mev$, eliminating a portion of the previously viable window. 

\newlength{\dmfigh}\setlength{\dmfigh}{0.34\textheight}
\begin{figure}[p]
    \makebox[\linewidth][l]{\hspace{\dimexpr 0.5\linewidth - 0.7297\dmfigh\relax}%
        \includegraphics[height=\dmfigh]{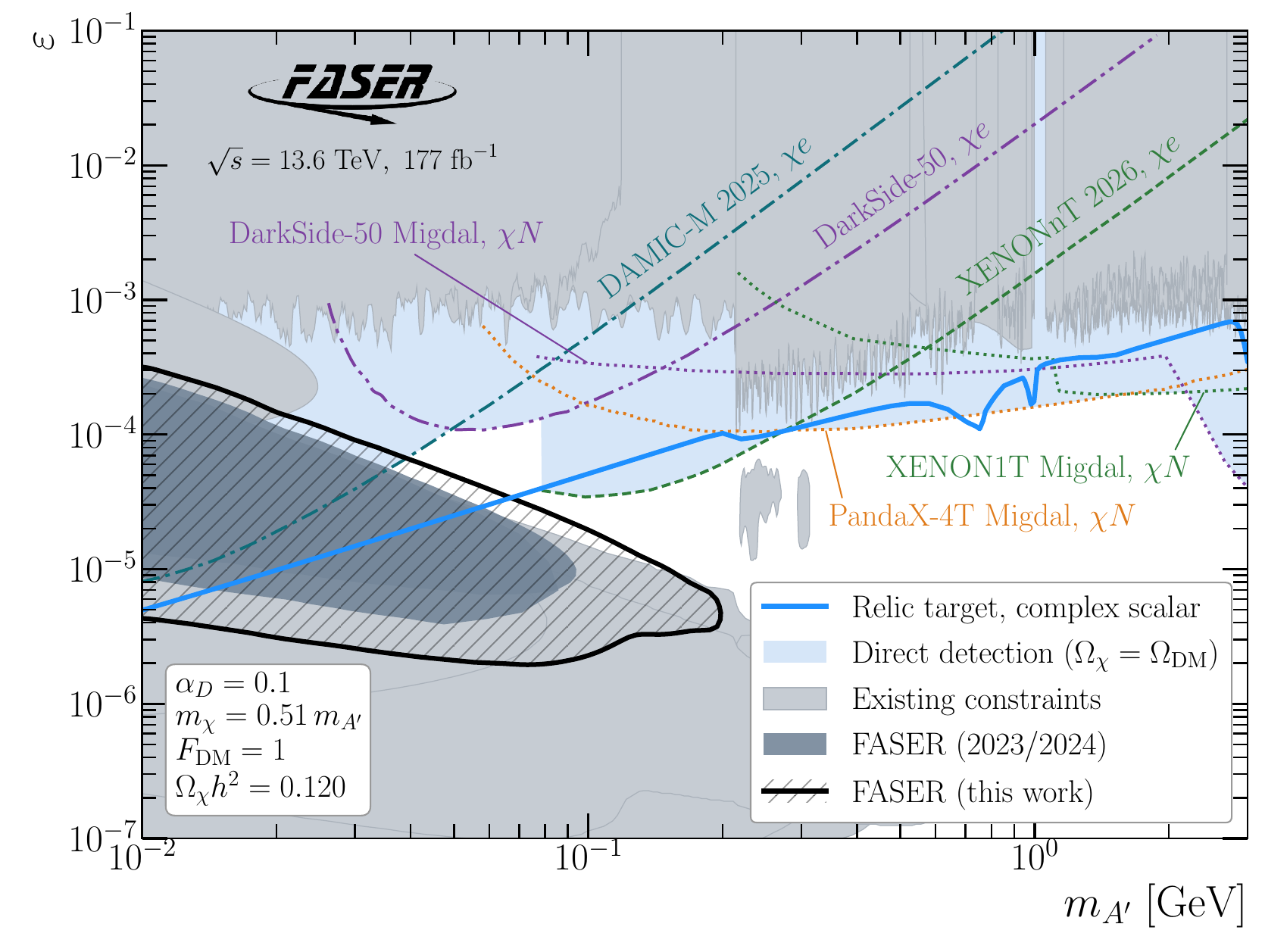}}
\caption{The thermal relic target line in the $(m_{A'}, \varepsilon)$ plane for complex scalar DM with $\alpha_D=0.1$ and $m_\chi=0.51\,m_{A'}$ (blue).  Also shown are exclusions from this search (black line, hatched), previous FASER results (dark gray)~\cite{FASER:2023tle,FASER:2024bbl}, and other dark photon searches (light gray), as in \MainFigDP. Direct detection excludes the light-blue region, assuming $\chi$ and $\chi^*$ constitute all of the DM ($\Omega_\chi h^2=0.120$) and a heavy mediator ($F_{\rm DM}=1$). 
The individual limits contributing to this exclusion are from searches for DM--electron scattering (DAMIC-M~\cite{DAMIC-M:2025luv}, DarkSide-50~\cite{DarkSide:2022knj}, and  XENONnT~\cite{XENON:2026gxb}) and DM--nucleus scattering via the Migdal effect~\cite{Ibe:2017yqa} (PandaX-4T~\cite{PandaX:2023xgl}, XENON1T~\cite{XENON:2019zpr}, and DarkSide-50~\cite{DarkSide:2022dhx}), as indicated.  The Migdal results have been rescaled by $(A/Z)^2$ to account for the proton-only dark photon coupling. 
The step at $m_{A'} \approx 80~\mev$ in the direct-detection bounds corresponds to $m_\chi = 40~\mev$, the lowest reported mass for the XENONnT limit.}
    \label{fig:darkphoton_dd}

    \bigskip
    \makebox[\linewidth][l]{\hspace{\dimexpr 0.5\linewidth - 0.7297\dmfigh\relax}%
        \includegraphics[height=\dmfigh]{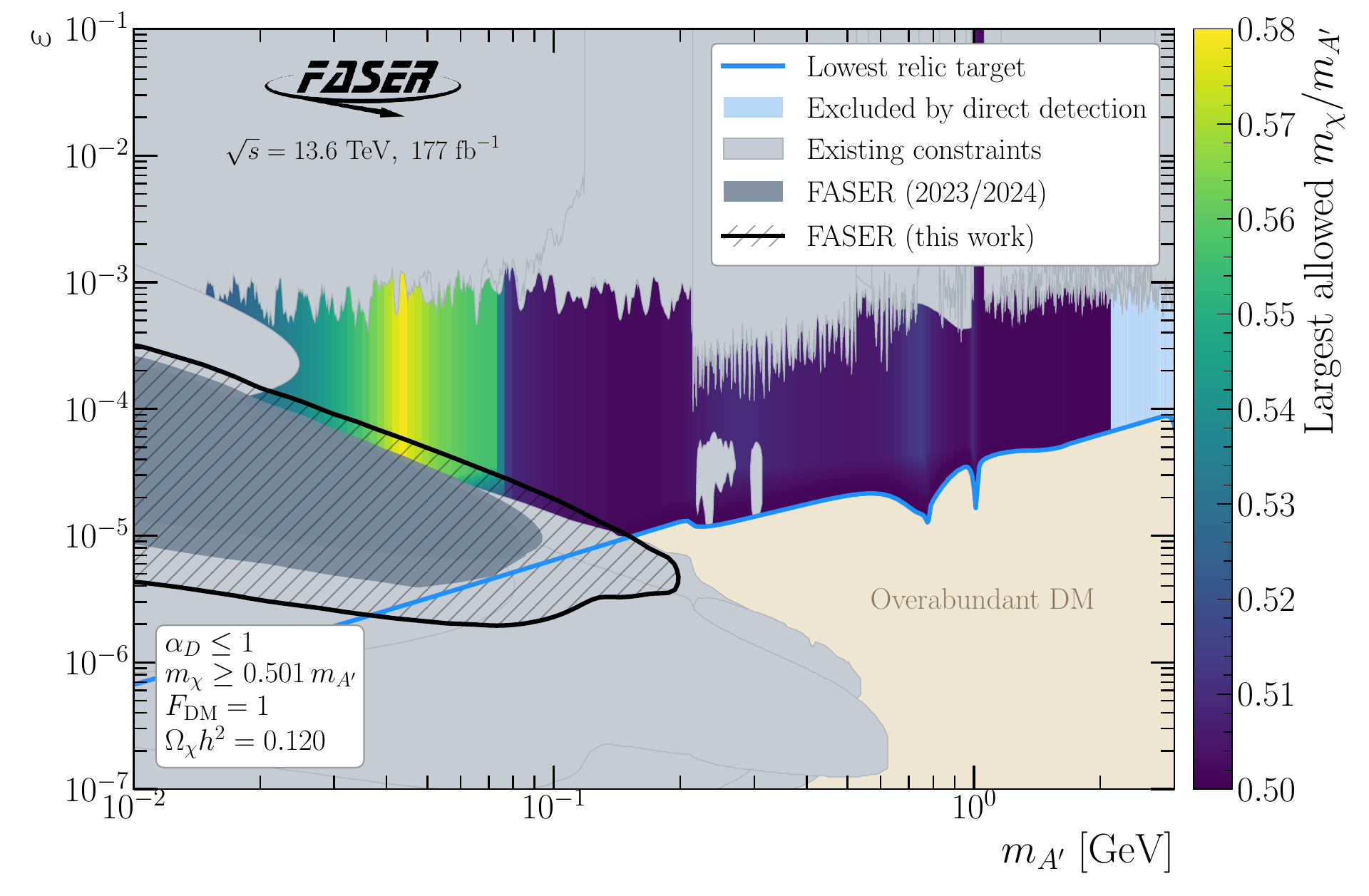}}
\caption{Viable regions of the $(m_{A'}, \varepsilon)$ plane for thermal complex scalar DM, along with the exclusions of \cref{fig:darkphoton_dd}. The color gives the largest mass ratio $m_\chi/m_{A'}$ for which a point reproduces $\Omega_\chi h^2=0.120$ with $\alpha_D\le1$ and is not excluded by direct-detection limits; all ratios between 0.501 and this value are viable. The blue line is the lowest possible relic target line, which is obtained for $m_\chi=0.501\,m_{A'}$ and $\alpha_D=1$; below it (tan), DM is overabundant in standard cosmology for all $m_\chi/m_{A'} > 0.501$ and $\alpha_D < 1$. In the light-blue region, direct detection excludes every mass ratio $m_\chi/m_{A'} \ge 0.501$. Assuming annihilation into SM final states only, no mass ratio above $m_\chi/m_{A'} = 0.578$ survives direct detection.}
    \label{fig:darkphoton_open_dd}
\end{figure}

To illustrate the dependence of these results on the choices of $\alpha_D$ and $m_\chi / m_{A'}$, it is important to make a few observations. For annihilation into SM states, both the relic target line and the direct detection bounds depend on $\varepsilon^2 \alpha_D$, so modifying $\alpha_D$ moves both by the same amount. Different choices of the mass ratio can move the relic target line and the direct detection bounds relative to each other, but this mass ratio is restricted to the range $0.5 < m_\chi/m_{A'} < 1$ for the reasons stated above. To show which mass ratios allow viable parameter space, the mass ratio is scanned over, starting at $m_\chi / m_{A'} = 0.501$ to avoid getting too close to the threshold $m_{A'} \approx 2 m_\chi$, where kinetic decoupling and late-time annihilation require a more careful treatment, up to the maximum $m_\chi / m_{A'}$ value that is not excluded by direct detection. For all mass ratios for which there is parameter space allowed by direct detection, the relic target line is then computed, assuming the conservative perturbativity limit $\alpha_D = 1$. (Considerations of the running of couplings to higher scales may impose stricter bounds~\cite{Reilly:2023frg}.) For the parameter space not excluded by direct detection, every point above this relic target line and not excluded by other bounds can be populated by decreasing $\alpha_D$. 

The viable parameter space is shown in \cref{fig:darkphoton_open_dd}. For mass ratios $m_\chi / m_{A'} > 0.578$, direct detection completely excludes the relic target line. For lower mass ratios, there is viable parameter space for masses $m_{A'} < 2.2~\gev$, mostly near the threshold at $m_{A'} \approx 2 m_\chi$, consistent with the conclusions of Ref.~\cite{Krnjaic:2025noj}. Above 2.2~GeV, direct detection excludes every mass ratio. For $m_{A'}$ in the range 15 to 75~MeV, where only DAMIC-M and DarkSide-50 electron-recoil limits apply, ratios up to $m_\chi / m_{A'} = 0.578$ remain viable. The upper edge corresponds to $m_\chi = 40~\mev$, the lowest mass reported by XENONnT. The results reported here newly exclude part of this region, i.e. parameter space not excluded by previous searches including earlier FASER results, for $m_{A'} \approx 19\text{--}150~\mev$ and $\varepsilon \approx 10^{-5}\text{--}10^{-4}$. It is important to note, however, that the direct detection constraints could be evaded for different DM models, such as Majorana fermion DM, whose scattering through the $A'$ is velocity- and spin-suppressed, and pseudo-Dirac (inelastic) DM, for which elastic scattering is absent at tree level~\cite{TuckerSmith:2001hy,Izaguirre:2015yja,Berlin:2018jbm,Krnjaic:2025noj}.

\FloatBarrier
\section*{Parameterized Signal Efficiencies}
\label{sec:parameterized_efficiencies}

The parameterized signal efficiencies are evaluated for the following charged final states:
$e^+e^-$, $\mu^+\mu^-$, $\pi^+\pi^-$.  Dedicated large-statistics samples with uniform energy and spatial distributions were simulated and subsequently passed through the analysis chain. These samples are flat in volume with a radius of 110~mm and a length of 4~m, corresponding to the decay volume plus the tracking spectrometer.
The efficiency is defined as the number of signal events in the full sample that pass all analysis selections (for each signal region) divided by the total number of simulated decays in the full sample in each LLP energy and decay-radius bin. The full sample extends to multi TeV energies with a radial extent of $r < 110$~mm. This efficiency is parameterized as a function of the LLP energy and radial position, and then fitted to the functions below. The parameterized efficiencies reproduce yields from dedicated full-simulation samples across relevant LLP masses and decay positions within 10\%, well within generator uncertainties. 

Each efficiency is fitted as the product of an energy-dependent term and a common radial turn-off,
\begin{equation}
    \epsilon(E,r) = A\, f(E)\, \left[1 + \tanh\left(-\frac{r-r_0}{r_1}\right)\right],
    \label{eq:eff_factorized}
\end{equation}
where $E$ and $r$ are the LLP energy and radial decay position, $A$ is a dimensionless amplitude, and $r_0$ and $r_1$ are the center and width of the radial turn-off. The energy dependence is
\begin{align}
    e^+e^-\text{, One-Plus Track:} &\quad f(E) = \left[1+e^{-(E-p_1)/p_2}\right]^{-1}, \label{eq:fit_ee_os}\\
    e^+e^-\text{, Segment:} &\quad f(E) = \left[1+e^{-(E-p_1)/p_2}\right]^{-1}\left[1+e^{-(E-p_3)/p_4}\right]^{-1} \nonumber\\
    &\quad \phantom{f(E) =}\times\left[1-c\left(1+e^{-(E-p_5)/p_6}\right)^{-1}\right], \label{eq:fit_ee_seg}\\
    e^+e^-\text{, Two Track:} &\quad f(E) = \left[1+e^{-(E-p_1)/p_2}\right]^{-1}\left[1+e^{(E-p_3)/p_4}\right]^{-1}, \label{eq:fit_ee_tt}\\
    \pi^+\pi^-\text{, One-Plus Track and Segment:} &\quad f(E) = \left[1+\mathrm{erf}\left(\frac{E-p_1}{p_2}\right)\right]\left[1+e^{-(E-p_3)/p_4}\right]^{-1}, \label{eq:fit_pipi_os}\\
    \pi^+\pi^-\text{, Two Track:} &\quad f(E) = \left[1+\tanh\left(\frac{E-p_1}{p_2}\right)\right] e^{-E/p_3}, \label{eq:fit_pipi_tt}\\
    \mu^+\mu^-\text{, Two Track:} &\quad f(E) = \left[1+\tanh\left(\frac{E-p_1}{p_2}\right)\right]\left[1+\tanh\left(\frac{E-p_3}{p_4}\right)\right] e^{-E/p_5} \ ,
    \label{eq:fit_mumu_tt}
\end{align}
where the parameters $p_i$ are energy-scale parameters and $c$ is a dimensionless parameter. For the $\mu^+\mu^-$ final state, only the Two Track SR is considered, since muons are unlikely to deposit more than 500~GeV in the calorimeter. The fitted parameter values are given in \cref{tab:efficiency-fit-params}.

\begin{figure}[!ht]
    \centering
    \begin{minipage}[t]{0.485\textwidth}
        \centering
        \includegraphics[width=\linewidth]{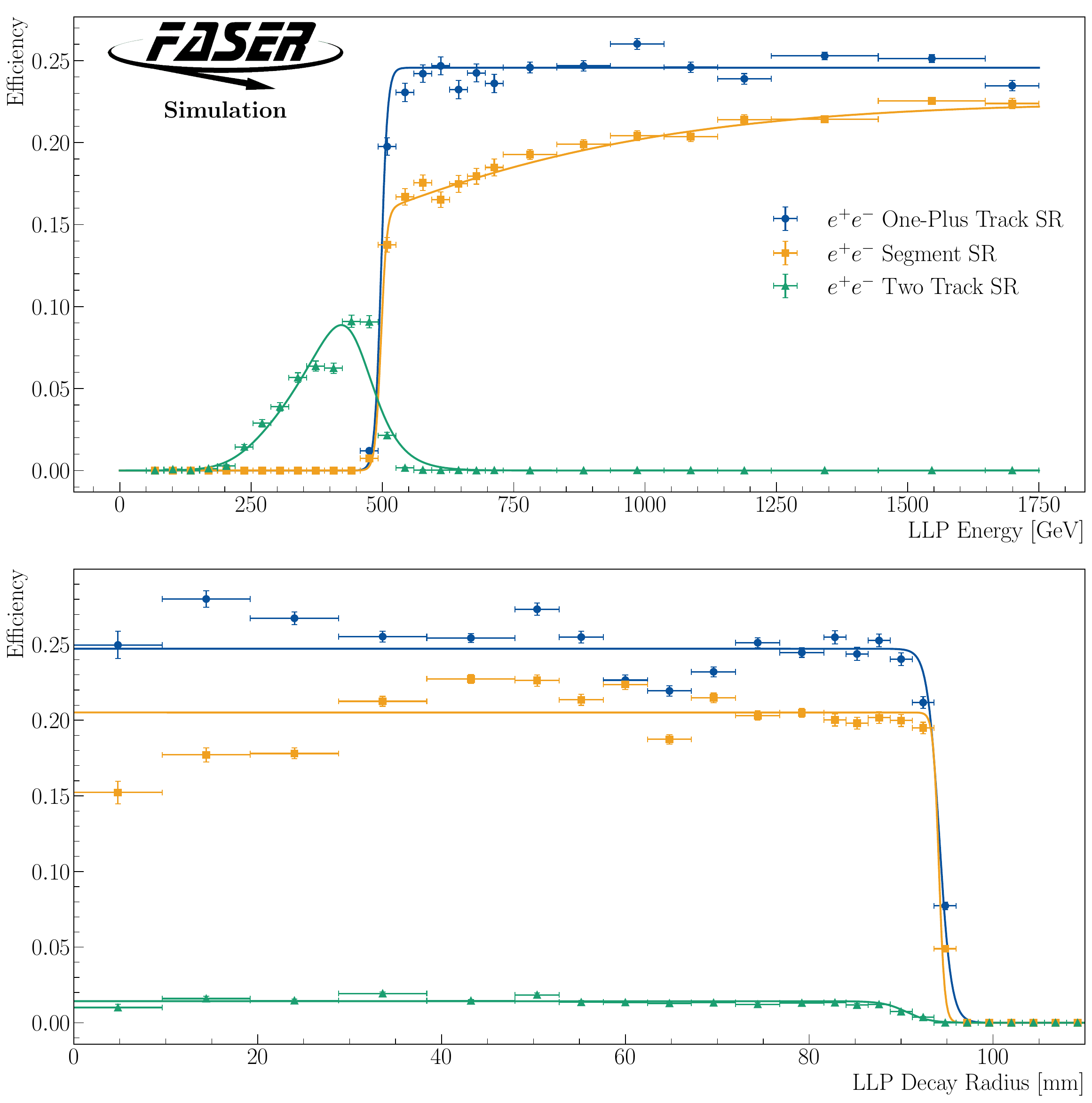}
        \caption{Signal efficiency for the $e^+e^-$ final state in the One-Plus Track SR (blue),  Segment SR (yellow), and Two Track SR (green) as a function of the LLP energy $E$ (top) and radial decay position $r$ (bottom). The points show the simulated signal efficiencies, while the solid curves show the parameterized fits. The turn-on at $E \simeq 500$~GeV reflects the calorimeter energy requirement, while the turn-off at $r \simeq 95$~mm corresponds to the fiducial track requirement. The Segment SR has a softer turn-on structure for the reasons outlined in the text. For the Two Track SR the calorimeter and tracking requirements necessitate the energy of the LLP to be between $\simeq$ 200 GeV and $\simeq$ 500 GeV.}
        \label{fig:paramfit_ee_combined}
    \end{minipage}\hfill
    \begin{minipage}[t]{0.485\textwidth}
        \centering
        \includegraphics[width=\linewidth]{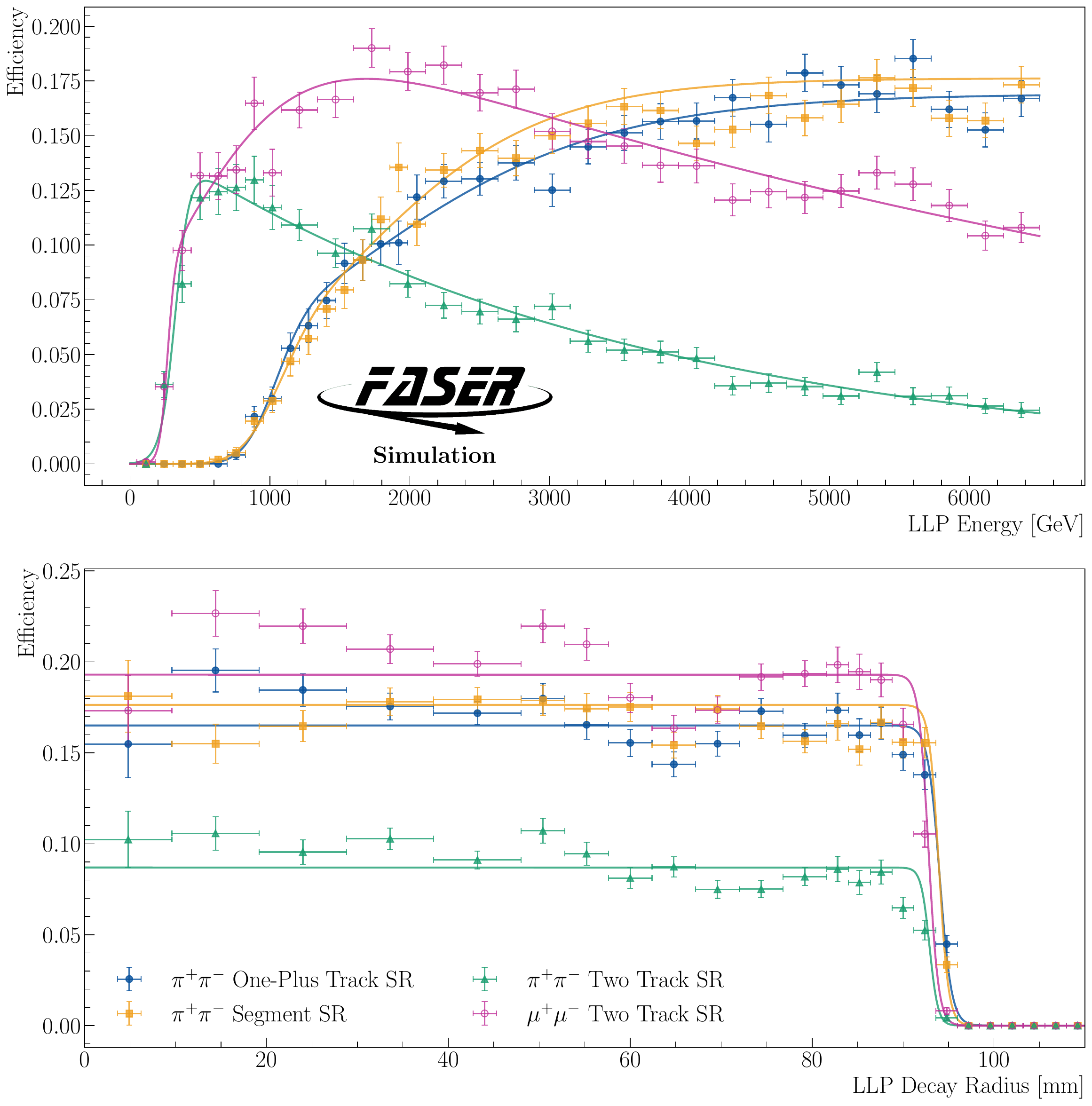}
        \caption{Signal efficiencies for the $\pi^+\pi^-$ final state for the One-Plus Track SR (blue),  Segment SR (yellow), and Two Track SR (green) as a function of the LLP energy $E$ (top) and radial decay position $r$ (bottom) are presented. Also presented is the signal efficiency for the $\mu^+\mu^-$ final state for the Two Track SR in magenta; muons do not deposit enough energy to appear in the former two SRs. The points show the simulated signal efficiencies, while the solid curves show the parameterized fits.}
        \label{fig:paramfit_pipimumu_combined}
    \end{minipage}
\end{figure}

The results of the $e^+e^-$ fits for all three signal regions are shown in \cref{fig:paramfit_ee_combined}. Fits presented here are only for the central predictions, but expressions for systematic variations were also computed. In the One-Plus Track SR the measured calorimeter energy closely tracks the LLP energy, so the energy requirement produces a sharp turn-on at 500~GeV. Similarly, for all SRs the radial fiducial track requirement produces a turn-off at 95~mm. The Segment SR for $e^+e^-$ final states has a different form when compared to the One-Plus Track SR due to the segment angle selection; when the two daughter particles reach a tracking station a few millimeters apart, the reconstruction can occasionally combine their hits into a steep, fake segment that fails segment angle selection. Higher energy decays produce more collimated pairs, so the efficiency increases up until a few TeV. In dark photon samples it was observed that there is an efficiency loss at several TeV. This can happen when two highly-collimated daughter particles lack enough separation to create more than one segment in all tracking stations, resulting in events that fail the $\ge2$ segment selection. This effect has been fit by using an average of several dark photon samples in the current functional form. The observed low efficiency in the Segment SR at very small radii is also due to inefficiencies in reconstructing segment angles correctly; but this region covers less than 5\% of the fiducial transverse area, so the effect on the signal yield is small. The Two Track SR also has a different form for $e^+e^-$ because it has two energy requirements: the calorimeter energy must be less than $\simeq 500$~GeV, while the track momentum requirements necessitate a minimum energy of $E \simeq 200$ GeV. Because both tracks must pass the momentum requirement, the efficiency rises gradually above 200~GeV, which produces the observed softer turn-on. The 500~GeV cut shows the expected sharper turn-off. In \cref{eq:fit_ee_tt} the two factors describe this shape together.

\begin{table}[!ht]
\centering
\caption{Efficiency fit parameter values for each final state and signal region. $A$ is a dimensionless amplitude; $p_i$ are energy-scale parameters; $c$ is dimensionless; and $r_0$ and $r_1$ are the radius turn-off center and width. The last column gives the fit function used for each row. Parameter values are quoted to the precision needed to reproduce the parameterized efficiencies and do not reflect fit uncertainties.}
\label{tab:efficiency-fit-params}
\small
\setlength{\tabcolsep}{2pt}
\begin{tabular}{l l c c c c c c c c c c c}
\toprule
Final State & Signal Region & $A$ & $p_1$ [GeV] & $p_2$ [GeV] & $p_3$ [GeV] & $p_4$ [GeV] & $p_5$ [GeV] & $p_6$ [GeV] & $c$ & $r_0$ [mm] & $r_1$ [mm] & Eq. \\
\midrule
$e^{+}e^{-}$ & One-Plus Track
& 0.168 & 497.5 & 5.986 & -- & -- & -- & -- & -- & 94.14 & 1.29  & (\ref{eq:fit_ee_os}) \\

$e^{+}e^{-}$ & Segment
& 0.156 & 497.1 & 5.450 & 170.0 & 387.6 & 4071 & 579.0 & 0.2259 & 94.11 & 0.61  & (\ref{eq:fit_ee_seg}) \\

$e^{+}e^{-}$ & Two Track
& 48.0 & 451.3 & 27.56 & 229.4 & 36.79 & -- & -- & -- & 90.59 & 2.55  & (\ref{eq:fit_ee_tt}) \\

$\pi^{+}\pi^{-}$ & One-Plus Track
& 0.0580 & 1006 & 253.4 & 1469 & 922.8 & -- & -- & -- & 94.02 & 1.30  & (\ref{eq:fit_pipi_os}) \\

$\pi^{+}\pi^{-}$ & Segment
& 0.0606 & 998.8 & 307.2 & 1534 & 684.0 & -- & -- & -- & 93.93 & 1.06  & (\ref{eq:fit_pipi_os}) \\

$\pi^{+}\pi^{-}$ & Two Track
& 0.0538 & 325.3 & 103.3 & 3431 & -- & -- & -- & -- & 92.91 & 0.92  & (\ref{eq:fit_pipi_tt}) \\

$\mu^{+}\mu^{-}$ & Two Track
& 0.0401 & 264.5 & 56.71 & 405.7 & 900.1 & 8278 & -- & -- & 92.80 & 1.08  & (\ref{eq:fit_mumu_tt}) \\
\bottomrule
\end{tabular}

\end{table}

For the $\pi^+\pi^-$ and $\mu^+\mu^-$ final states, the energy measured in the calorimeter does not closely track the LLP energy: muons are minimum-ionizing particles and only a fraction of the pion energy is deposited in the calorimeter.\footnote{The calorimeter response has been validated in test beam data~\cite{Cavanagh:2022udp} for charged pions at 120~GeV.} In the One-Plus Track and Segment SRs, the $E_{\text{cal}}>500~$GeV requirement therefore produces a gradual turn-on at higher LLP energies. In the Two Track SR the $E_{\text{cal}}<500~$GeV requirement causes the efficiency to decrease at high energies, which is modeled as a decaying exponential factor. Only the Two Track SR is considered for the $\mu^+\mu^-$ final state because muons do not deposit significant energy in the calorimeter. 

\section*{Systematic Uncertainties for Other Models}
\label{sec:other_model_systematics}

Detailed here are the systematic uncertainties for the other models we presented results for in the End Matter. Systematic uncertainties related to luminosity, track-efficiency, and segment-efficiency are identical for all models and are given in Table~I of the main text. The model-dependent uncertainties for the other models we consider are listed in \cref{tab:systematics_other_models}, evaluated in the same manner as for the dark photon. The values presented are the mean effect on the signal yield for mass and coupling points with more than 0.01 expected events in each SR. For the dark Higgs boson and dark photons from dark Higgs decays, B-meson production is modeled with the POWHEG+Pythia predictions of Ref.~\cite{Buonocore:2023kna}, and the production-flux uncertainty is obtained by varying the renormalization and factorization scales by a factor of two. For other models it arises from the spread of the forward-hadron generators, as in the dark photon case. 

\begin{table}[!ht]
    \caption{Model-dependent systematic uncertainties: mean effect on the signal yield in each SR for the models of the End Matter.}
    \label{tab:systematics_other_models}
    \centering
    \begin{tabular}{@{} l c c c @{}}
    \toprule
    Source & One-Plus Track & Segment & Two Track \\
    \midrule
    \multicolumn{4}{@{}l}{\textit{$U(1)_{B-L}$ gauge boson}} \\
    \quad Production flux & 18\% & 18\% & 15\% \\
    \quad Bremsstrahlung & 8\% & 7\% & $<$1\% \\
    \quad Calorimeter scale & 4\% & 3\% & 20\% \\
    \quad Momentum scale & 0.4\% & -- & 9\% \\
    \quad Momentum resolution & $<$0.1\% & -- & 0.2\% \\
    \addlinespace
    \multicolumn{4}{@{}l}{\textit{Dark Higgs boson}} \\
    \quad Production flux & 56\% & 56\% & 53\% \\
    \quad Calorimeter scale & 8\% & 8\% & 2\% \\
    \quad Momentum scale & 0.1\% & -- & 3\% \\
    \quad Momentum resolution & $<$0.1\% & -- & 0.4\% \\
    \addlinespace
    \multicolumn{4}{@{}l}{\textit{Dark photon from dark Higgs decays}} \\
    \quad Production flux & 54\% & 54\% & 52\% \\
    \quad Calorimeter scale & 7\% & 6\% & 11\% \\
    \quad Momentum scale & 0.5\% & -- & 10\% \\
    \quad Momentum resolution & $<$0.1\% & -- & 0.5\% \\
    \addlinespace
    \multicolumn{4}{@{}l}{\textit{Up-philic scalar}} \\
    \quad Production flux & 72\% & 72\% & 66\% \\
    \quad Calorimeter scale & 7\% & 7\% & 4\% \\
    \quad Momentum scale & 0.1\% & -- & 2\% \\
    \quad Momentum resolution & $<$0.1\% & -- & 0.3\% \\
    \addlinespace
    \multicolumn{4}{@{}l}{\textit{Protophobic gauge boson}} \\
    \quad Production flux & 24\% & 25\% & 37\% \\
    \quad Bremsstrahlung & 38\% & 38\% & $<$1\% \\
    \quad Calorimeter scale & 1\% & 1\% & 24\% \\
    \quad Momentum scale & 0.3\% & -- & 8\% \\
    \quad Momentum resolution & $<$0.1\% & -- & 0.1\% \\
    \bottomrule
    \end{tabular}
\end{table}

\FloatBarrier

\end{document}